\AddToHook{package/hyperref/before}{\RequirePackage[explicit]{titlesec}}
\documentclass[fleqn,10pt]{wlscirep}
\usepackage[utf8]{inputenc}
\usepackage[T1]{fontenc}
\usepackage{parskip}
\usepackage{float}
\usepackage{placeins}
\usepackage{textcomp}
\usepackage{gensymb}
\let\preprintbibliography\thebibliography
\renewcommand{\thebibliography}[1]{%
    \preprintbibliography{#1}%
    \setlength{\parskip}{2pt}%
    \setlength{\parsep}{2pt}%
}

\makeatletter
\renewcommand{\AB@authnote}[1]{%
    \ifnum\pdfstrcmp{#1}{0}=0\relax
    \else\textsuperscript{\normalfont#1}\fi
}
\newcommand{\printkeywords}{%
    \noindent{\small\sffamily\textbf{Keywords:} \textit{\@keywords}}\par
    \vspace{0.75em}%
}
\makeatother

\title{Dispersion Programming of Three-Dimensional Architected Metamaterials}

\author[1]{Yu-Tong Wang}
\author[2]{Marco Maurizi}
\author[3,4,5]{Xiaoyu Rayne Zheng}
\author[1,*]{Yun Jing}

\affil[1]{Graduate Program in Acoustics, The Pennsylvania State University, University Park, PA 16802, USA}
\affil[2]{The Italian Institute of Artificial Intelligence (AI4I), Corso Castelfidardo 22, 10129 Torino TO, Italy}
\affil[3]{Department of Materials Science and Engineering, University of California Berkeley, Berkeley, CA, USA}
\affil[4]{Department of Civil and Environmental Engineering, University of California Los Angeles, Los Angeles, CA, USA}
\affil[5]{Energy Technology Area, Lawrence Berkeley National Laboratory, Berkeley, CA, USA}
\affil[*]{E-mail: yqj5201@psu.edu}


\begin{abstract}
Elastic metamaterials unlock wave-manipulation functionalities beyond those of their constituents, including bandgaps, extreme anisotropy and tailored group velocities. Directly programming dispersion relations connects unit-cell architecture to wave propagation, but identifying three-dimensional structures with prescribed longitudinal and transverse responses remains challenging. Here, we introduce GraphPhononic, an autoregressive graph-based framework that designs truss metamaterials to match paired acoustic dispersion branches along a principal propagation direction. A physics-conditioned graph neural surrogate incorporates long-wavelength wave-speed estimates from low-fidelity homogenization and learns corrections and finite-wavelength branch shapes from approximately 5,000 high-fidelity finite-element responses. Physics conditioning reduces wave-speed prediction errors by 50-60\% for unseen architectures outside the training density range. With an error of approximately 6\% on unseen paired target polarizations, we demonstrate selective tuning of either polarization while preserving the companion response. Dispersion shaping further tunes the transition toward nearly flat branches under prescribed long-wavelength wave-speed targets, producing plateaus at different frequencies with reduced group velocity for both polarizations. Normalized dispersion targets enable scale-agnostic and largely material-agnostic inverse design. These results extend dispersion engineering beyond scalar bandgap metrics, opening routes to architected materials that harness tailored longitudinal and transverse wave propagation for impedance matching, mode conversion, energy harvesting and super-resolution imaging.
\end{abstract}

\begin{document}
\maketitle
\thispagestyle{empty}
\vspace{-12pt}
\printkeywords

\section{Introduction}
Metamaterials expand mechanical design from the selection of constituent materials to the programming of architecture. By tailoring the internal architecture of a unit cell, its effective responses can be engineered beyond those available from the base material alone. Among them, elastic metamaterials are of particular interest as they unlock unprecedented functionalities, including bandgaps that forbid wave transmission in certain frequency ranges \cite{Hussein2014}, directional anisotropy in wave propagation \cite{Zelhofer2017, lee2025anisotropic-3f7}, near-zero or negative group velocities \cite{Goh2019, Park2019}, and negative mass density or modulus near resonance \cite{liu2000locally-0c8, Dong2017va}. These wave-manipulation capabilities underpin applications including vibration isolation \cite{An2019, huang2025application-930}, cloaking \cite{Achaoui2020, Kadic2020}, and energy harvesting \cite{Hu2021, Wen2022}.

Realizing these functionalities on demand requires identifying unit-cell architectures that produce prescribed wave behavior. Early design approaches largely relied on heuristic exploration and parameter sweeps within canonical geometric motifs \cite{liu2000locally-0c8}, such as cylindrical or spherical inclusions embedded in a host matrix or layered composites. Such approaches were sufficient for demonstrating interesting elastodynamic behaviors but offered little freedom to access the broader space of achievable responses. Recently, computational inverse-design methods have substantially broadened this space. Topology optimization formulates the design objective as a mathematical function and iteratively updates the unit cell layout to approach a target performance. It has been applied to maximizing bandgap width \cite{sigmund2003systematic-de6, Li2016, Han2019, Zhang2021qgp, Zhang2019p7vj, Lu2017, Liao2024, Wu2025}, enhancing evanescent-wave attenuation \cite{Chen2017fs, Chen2019h1r}, shaping dispersion relations \cite{Park2015, andreassen2016optimization-337, Jia2022, Ma2013, Ma2015}, and tailoring dynamic effective properties \cite{dong2022reflective-2f3, dong2023porous-solid-531}.
However, the iterative optimization process typically requires repeated numerical simulations, which can become computationally expensive in large three-dimensional (3D) design spaces and limit broad exploration and rapid design \cite{Lu2017}. Data-driven methods, instead, take a fundamentally different approach by learning surrogate mappings from precomputed structure--property datasets. Once trained, these models enable rapid prediction, generation or surrogate-assisted optimization without repeatedly solving the governing equations at inference time. Promising results have been demonstrated for eigenfrequency prediction \cite{Finol2019, Jiang2022, Han2022,  Wang2022n0t, Liu2019u9, Chatterjee2021, Wang2023fkh, Ogren2024, Karthik2024, Wan2024},  bandgap engineering \cite{Li20201vp, Liu2019, Wang2021, Wang2022due, Chen2022, Liu20221ji, liu2022deep-776, Han2022, Han2023, Zhang2024bgg, Deng2025}, and anisotropy tuning for directional elastic-wave control \cite{Zhang2021, zhou2023inverse-344}. 

Despite these advances, existing inverse-design studies remain constrained in two important ways. First,  many inverse-design studies describe the target response through scalar bandgap measures, such as center frequency or gap width \cite{Gazonas2006, sigmund2003systematic-de6}. These measures identify frequency intervals in which propagation is suppressed, but overlook the rich dynamic fingerprint encoded in the pass bands. Within these bands, dispersion curves determine phase and group velocities across frequencies and propagation directions, providing the physical basis for directional energy transport, backward-wave propagation, and wave focusing. Scalar bandgap measures leave these aspects of pass-band behavior unspecified. Second, current design representations face a fundamental trade-off between tractability and generality. Unit-cell architectures are typically described through either prescribed geometric parameters \cite{Liu2019,Park2025,Chen2025} or pixelated material distributions \cite{Jiang2022, Han2022, sigmund2003systematic-de6, Park2015, Li2016, andreassen2016optimization-337, Chen2017fs, Han2019, Chen2019h1r, Li20201vp, Zhang2021qgp, Wang2021}. Prescribed parameterizations encode structures using a small set of predefined geometric variables, rendering the design problem tractable but inherently restricting the accessible architectural space. Pixelated representations offer greater geometric freedom and have been widely adopted for 2D or quasi-2D domains. However, extending this paradigm to 3D as voxelated structures substantially amplifies both the number of design variables and the associated computational cost \cite{Li2019gtk, xiong2024bandgap-562}. Low-volume-fraction architected materials further expose this limitation, as fine volumetric resolution is required to capture thin or sparse features without artificial thickening, loss of geometric detail, or numerical artifacts. Together, these limitations hinder the scalable exploration of complex 3D architectures and their associated wave functionalities. This need is amplified by advances in additive manufacturing, which increasingly enable the fabrication of complex 3D architected materials \cite{Meza2014, Schaedler2015}. Truss metamaterials are particularly promising, combining low density and load-bearing capacity with rich topological tunability \cite{Panetta2015, Zheng2023, Maurizi2025}. While recent data-driven efforts have successfully inversely designed 3D trusses for finite-structure vibration transmission \cite{Maurizi2025}, such spectra depend on macroscale parameters including boundary conditions, overall size, and tessellation. Consequently, a design generated to suppress vibration over a prescribed frequency range may no longer provide the desired attenuation when incorporated into a device with different dimensions or mounting conditions. This motivates targeting bulk-periodic dispersion relations, which connect unit-cell architecture to wave propagation without specifying a particular finite assembly.

To address these challenges, we present GraphPhononic, an autoregressive graph-based framework for the inverse design of 3D truss metamaterials with prescribed paired acoustic dispersion. Building on the graph representation and inverse-search foundation of Maurizi et al. \cite{Maurizi2025}, the framework couples a target-conditioned policy that generates candidate architectures with a physics-conditioned surrogate that predicts their longitudinal and transverse acoustic branches along the bulk-periodic $\Gamma$--X path. Periodic homogenization supplies a prior for the long-wavelength acoustic scales, while learned branch shapes describe the finite-wavelength response. The policy and surrogate jointly guide searches over strut connectivity and relative density to match both prescribed branches. We first characterize the dispersion response space through its wave-speed contrasts and branch shapes, then demonstrate three inverse-design objectives. Finite-element simulations of generated structures yield a combined normalized mean absolute error of approximately 6\% for held-out paired dispersion targets. Selective polarization tuning adjusts one branch with a constrained companion response, and dispersion shaping varies the onset and level of plateaus under prescribed initial slopes. Together, these objectives connect architectural design to polarization-dependent propagation and the frequency dependence of group velocity.

\section{Results}

\begin{figure}[tbp]
    \centering
    \includegraphics[width=1\linewidth]{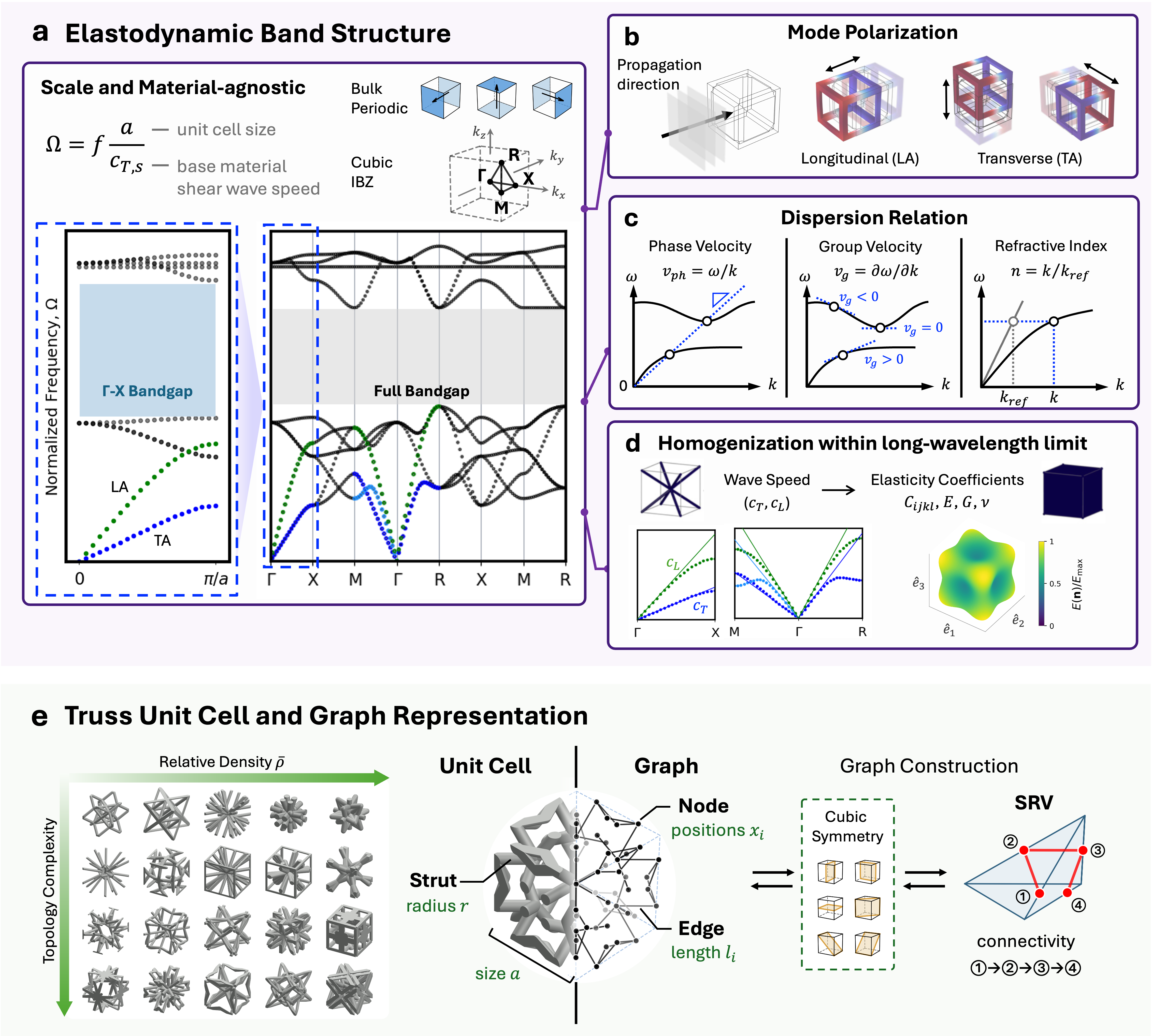}
    \caption{\textbf{Elastodynamic band structure and graph-represented truss unit cells.} (a) Bulk-periodic band structures describe acoustic branches and directional and complete bandgaps, with frequency scaling across sizes and constituent materials at fixed dimensionless geometry and constituent Poisson's ratio. (b) Longitudinal and transverse acoustic modes are distinguished by their polarization relative to the propagation direction. (c) Dispersion curves determine phase and group velocities and the refractive index relative to a specified reference medium. (d) Initial acoustic slopes connect long-wavelength wave speeds to effective elasticity. Solid lines show linear long-wavelength approximations, and dots show simulated eigenfrequencies. Blue and green denote transverse and longitudinal modes, respectively. The surface's radius and color represent normalized directional Young's modulus, \(E(\mathbf n)/E_{\max}\), where \(\mathbf n\) is the loading direction and \(E_{\max}\) is the maximum over all directions. Panels (a)--(d) illustrate the broader dispersion descriptors that motivate inverse design. (e) Truss unit cells span different connectivities and relative densities and are encoded through junction positions, strut connectivity, and geometric attributes. Cubic symmetry reconstructs the unit cell from a smallest representative volume (SRV).}
    \label{fig:overview}
\end{figure}

\subsection{Dispersion response space}
\label{sec:dispersion-response-space}
Figure~\ref{fig:overview} illustrates how the elastodynamic band structure connects unit-cell architecture to elastic-wave propagation. In the long-wavelength limit ($k\rightarrow 0$), the initial acoustic slopes govern the effective wave speed, linking to homogenized elasticity (Figure~\ref{fig:overview}d). Away from the Brillouin zone center, the dispersion relation determines the phase velocity, group velocity, and refractive index relative to a reference medium (Figure~\ref{fig:overview}c). Along the principal axes of cubic lattices, acoustic modes separate into longitudinal and transverse branches according to their polarization relative to the propagation direction (Figure~\ref{fig:overview}b). To explore these responses across diverse truss architectures, each unit cell is represented as a spatially embedded graph $G(V,E)$. Nodes define structural junctions, while edges specify strut connectivity. Nodal coordinates, strut lengths, and radii describe the geometry (Figure~\ref{fig:overview}e). Cubic symmetry is enforced by constructing the graph within a tetrahedral smallest representative volume (SRV) and expanding it through mirror reflections. This graph-based representation enables exploration of diverse truss topologies and geometries while allowing symmetry and connectivity constraints to be incorporated during graph construction.

The response dataset contains 5,112 graph--response pairs for cubically symmetric truss unit cells with relative densities $\bar\rho$ randomly assigned between 0.05 and 0.25. Each assigned density is realized through a uniform strut radius, and bulk-periodic dispersion is obtained from finite-element simulations (see Materials and Methods). As a proof of concept, we formulate the inverse-design target in terms of the paired transverse acoustic (TA) and longitudinal acoustic (LA) branches along the $\Gamma$--X path. Cubic symmetry makes the two transverse branches degenerate along this path, so one representative branch is retained as the TA response. Frequencies are normalized as
\begin{equation}
\Omega=\frac{fa}{c_{T,s}}, \qquad c_{T,s}=\sqrt{\frac{E_s}{2\rho_s(1+\nu_s)}}
\label{eq:normalized-frequency}
\end{equation}
where $f$ is frequency in Hz, $a$ is the unit-cell size, and $c_{T,s}$ is the constituent shear-wave speed. This normalization provides a scale-agnostic and largely material-agnostic representation of dispersion, separating the architectural response from frequency scaling associated with cell size, constituent Young's modulus $E_s$, and density $\rho_s$. Constituent Poisson's ratio $\nu_s$ retains a weak influence on the normalized response. Physical frequencies are recovered through $f=\Omega c_{T,s}/a$. The normalized wavevector $q=k/k_X$, with $k_X=\pi/a$, runs from zero at $\Gamma$ to one at X.

\begin{figure}[!htbp]
    \centering
    \includegraphics[width=1\linewidth]{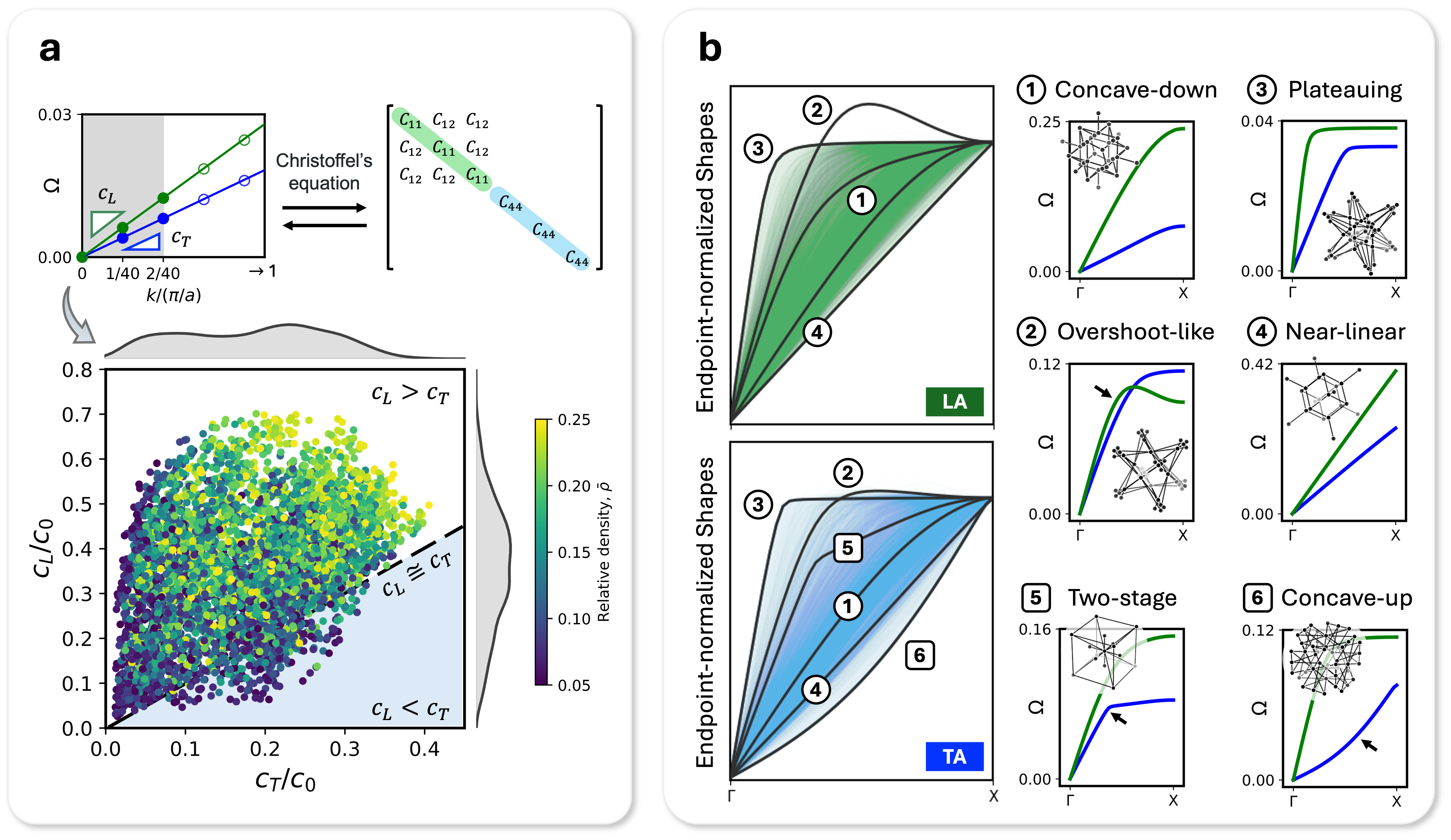}
    \caption{\textbf{Dispersion response space of graph-based truss lattices along $\Gamma$--X.} (a) Longitudinal and transverse wave speeds, $c_L/c_0$ and $c_T/c_0$, where $c_0=\sqrt{E_s/\rho_s}$ and $E_s$ and $\rho_s$ are the constituent Young's modulus and density. Points represent graph--response pairs and are colored by relative density $\bar{\rho}$. The dashed line marks $c_L=c_T$, separating conventional and reversed speed ordering. Gray shaded profiles above and beside the scatter plot show the distributions of transverse and longitudinal wave speeds, respectively. The upper schematic relates the initial acoustic slopes to \(C_{11}\) and \(C_{44}\) through Christoffel's equation. Slopes are obtained by least-squares fitting through the origin using the first three points of the 41-point path at \(q=0,1/40,2/40\), where \(q=k/(\pi/a)\). (b) TA and LA branch galleries showing the diversity of endpoint-normalized shapes, $\Omega_j(q)/\Omega_j(1)$ for $j\in\{T,L\}$, with each branch divided by its own frequency at X. Black curves highlight characteristic profiles, with numbered labels linking them to six representative examples at right. Each example shows paired dispersion curves and the corresponding unit-cell graph representation. Example 4 is the fluorite lattice, with near-linear branches for both polarizations. The paired example curves retain the normalized frequency scale $\Omega=fa/c_{T,s}$, where $c_{T,s}$ is the constituent shear-wave speed. Blue denotes TA and green denotes LA. Arrows highlight the indicated branch features.}
    \label{fig:dispersion-space}
\end{figure}

Figure~\ref{fig:dispersion-space} summarizes the resulting response space through its long-wavelength wave speeds and finite-wavelength branch profiles. The long-wavelength wave speeds are estimated from the initial branch slopes using the first three sampled wavevector points near \(\Gamma\) (Figure~\ref{fig:dispersion-space}a). The response space spans a wide range of longitudinal-to-transverse speed ratios of approximately \(c_L/c_T=0.31\)--\(20.22\). This range encompasses regimes of conventional faster longitudinal propagation \(c_L>c_T\), near-degenerate speeds \(c_L\approx c_T\), and reversed velocity ordering \(c_L<c_T\) where transverse waves can travel more than three times faster than longitudinal waves. Along $\Gamma$--X, Christoffel's equation relates these wave speeds to the effective elastic stiffnesses $C_{11}$ and $C_{44}$. To compare dispersion profiles independently of absolute frequency scale, each branch in the gallery of Figure~\ref{fig:dispersion-space}b is divided by its own frequency at X. The galleries reveal representative near-linear, plateauing, concave-up, concave-down, two-stage, and overshoot-like profiles within the response space. Notably, only one architecture in the dataset exhibits near-linear dispersion across both the TA and LA branches (Figure~\ref{fig:dispersion-space}b, example 4). This structure corresponds to the fluorite lattice, a known truss architecture previously studied for its mechanical properties \cite{babaee2012mechanical-e68,yu2021effective-81a,yu2019structure-property-0fe} and airborne sound absorption \cite{Chua2023}. Yet, to the best of our knowledge, the elastic-wave dispersion relations of this regular fluorite truss lattice have not previously been reported. Near-linearity supports weakly dispersive propagation and motivates broadband pulse transmission and elastic-wave focusing \cite{Ma2013,zhang2026topology-d86}. Plateauing branches instead exhibit low group velocities over an extended wavevector interval, while overshoot-like profiles contain an interior frequency maximum characteristic of maxon-like dispersion, where the group velocity along $\Gamma$--X vanishes before becoming negative on the descending segment \cite{Kazemi2023,Zhang2024l7c}. These results show that truss architecture offers substantial freedom to tailor paired acoustic dispersion, motivating inverse design to identify structures with prescribed longitudinal and transverse responses.

\subsection{Inverse design of paired acoustic dispersion}
\label{sec:inverse-heldout}
GraphPhononic couples a target-conditioned graph-generation policy with a physics-conditioned surrogate to guide inverse search through the truss design space. The sequential graph-generation and search framework, previously used to match a single transmission response \cite{Maurizi2025}, is adapted here to jointly match prescribed TA and LA dispersion. Both target branches condition the policy's construction decisions, while their equally weighted normalized errors guide candidate evaluation. The surrogate uses periodic homogenization with beam elements to estimate long-wavelength wave speeds for each candidate graph and relative density. It refines the corresponding scale estimates through learned multiplicative corrections and combines them with learned branch shapes to predict both dispersion curves. Surrogate prediction accuracy and the contribution of physics conditioning are reported in \nameref{sec:surrogate-validation}. At construction step \(t\), the state \(\mathbf{s}_t=(G_t,\mathbf{y}^{\star})\) comprises the partial SRV graph \(G_t\) and the paired target dispersion curves \(\mathbf{y}^{\star}\). The policy \(\pi_\theta(\mathbf{a}_t\mid\mathbf{s}_t)\), with learned parameters \(\theta\), assigns probabilities to actions \(\mathbf{a}_t=((u_t,v_t),S_t)\), where \(u_t\) and \(v_t\) are the endpoints of a proposed strut and \(S_t\) indicates whether construction terminates. Each strut addition updates \(G_t\) to \(G_{t+1}\), with action masks enforcing connectivity and unit-cell boundary requirements. Once construction terminates, the policy proposes candidate relative densities. The surrogate evaluates the resulting graphs, and their equally weighted TA and LA normalized errors determine the matching reward. A lower combined error yields a higher reward. Imitation learning initializes the policy to reproduce construction sequences and relative densities from training graph--response pairs. Reinforcement learning then updates the policy to favor construction sequences that yield higher rewards. Paired targets for this stage are formed by rescaling and recombining training branches, allowing policy refinement without a known matching structure for each target. During inference, Monte Carlo tree search uses policy probabilities to explore alternative construction sequences. Each rollout tests a possible completion of a partial graph, using the candidate's surrogate-evaluated reward to assess earlier choices and guide subsequent search. The selected structures undergo finite-element eigenfrequency analysis to verify agreement with the targets.

We first evaluate inverse-design performance using paired TA and LA targets from the held-out test set. These targets have known realizations in the design space yet unseen during training. Agreement between the targets and simulated responses is quantified by $\mathrm{NMAE}_{\mathrm{TA}}$ and $\mathrm{NMAE}_{\mathrm{LA}}$, defined in Equation~\eqref{eq:inverse-branch-error}. GraphPhononic achieves mean errors of 6.15\% for TA and 5.66\% for LA, giving an equally weighted combined NMAE of 5.91\%. 

\begin{figure}[tbp]
    \centering
    \includegraphics[width=1\linewidth,height=0.64\textheight,keepaspectratio]{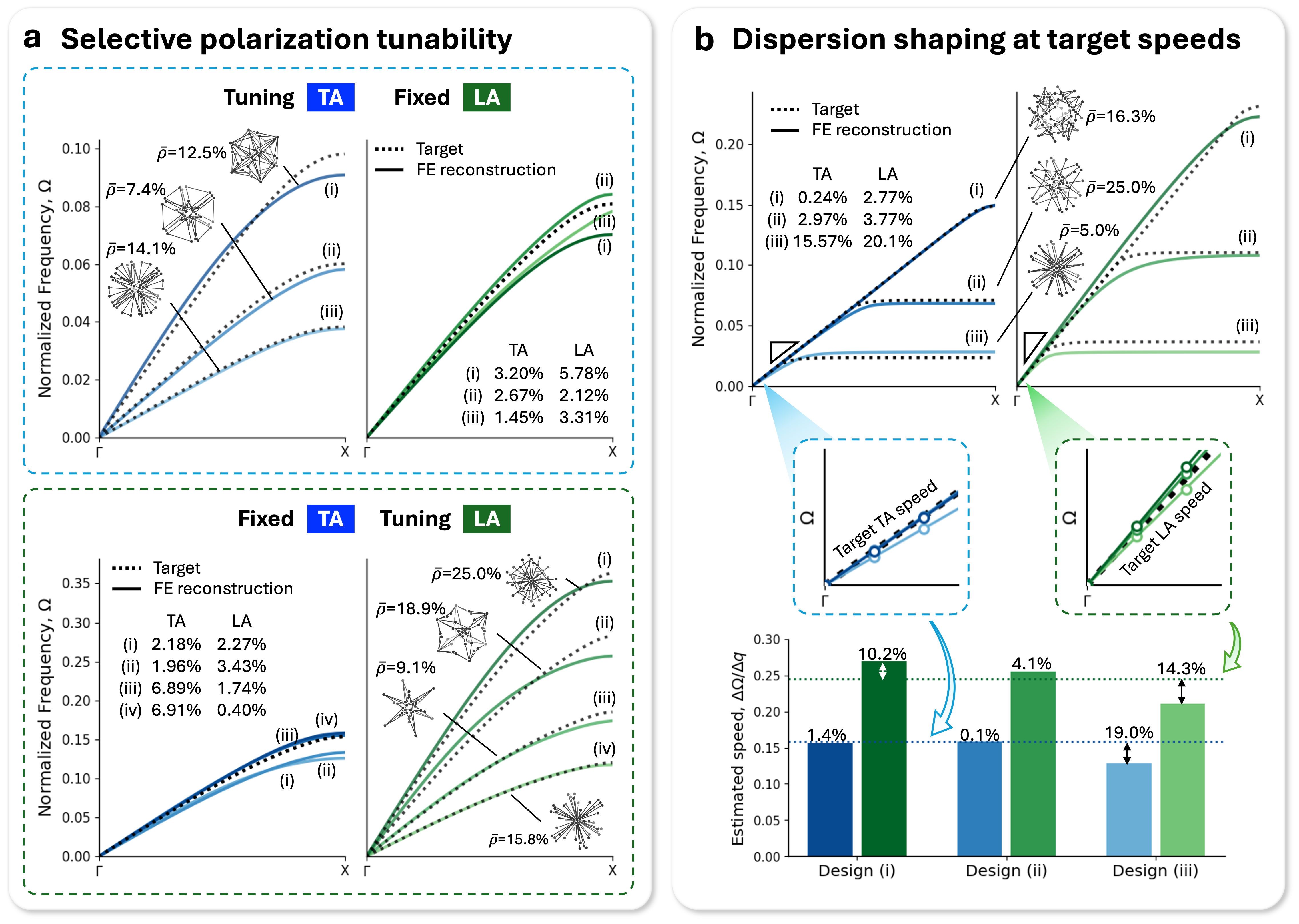}
    \caption{\textbf{Inverse design of paired longitudinal and transverse acoustic branches along $\Gamma$--X.} (a) Selective tuning of one branch while prescribing its companion. The upper pair of plots varies the TA target while prescribing a common LA branch for three designs, labeled (i)--(iii). The lower pair varies the LA target while prescribing a common TA branch for four designs, labeled (i)--(iv). Graph representations and relative densities accompany the tuned branches. The tables report branch-wise NMAEs as percentages. (b) Dispersion shaping at prescribed long-wavelength speeds. Paired targets share branch-specific initial slopes and vary in plateau onset and level. The upper left and upper right plots show TA and LA branches, respectively. Labels (i)--(iii) identify the generated structures and paired responses, with relative densities accompanying the graph representations. Black triangles mark the prescribed initial slopes, and the table reports branch-wise NMAEs. The lower plot in panel (b) compares simulated secant slopes over the first three wavevector intervals near $\Gamma$ with dotted target-slope lines. Bar annotations give absolute percentage errors relative to each design's target secant slope. Throughout, blue and green denote TA and LA, dotted curves show targets, and solid curves show simulated responses of the generated structures. Frequencies are expressed as $\Omega=fa/c_{T,s}$, where $a$ is the unit-cell size and $c_{T,s}=\sqrt{E_s/[2\rho_s(1+\nu_s)]}$ is the constituent shear-wave speed, and $q=k/(\pi/a)$.}
    \label{fig:inverse-design-results}
\end{figure}

\subsubsection{Selective tuning of longitudinal and transverse branches}
\label{sec:inverse-selective-tuning}
Longitudinal and transverse responses arise from the same truss architecture, making selective control a coupled design problem. We examine this coupling through two families of paired dispersion targets. Within each family, the targets prescribe different long-wavelength speeds for one polarization while retaining a common normalized branch shape. The companion dispersion curve is held fixed over the full \(\Gamma\)--X path. For TA tuning (Figure~\ref{fig:inverse-design-results}a, upper), the targets vary \(c_T/c_0\) from \(0.0594\) to \(0.1522\) at fixed \(c_L/c_0=0.1259\), where \(c_0=\sqrt{E_s/\rho_s}\). The three generated structures reproduce the prescribed TA ordering, with branch-wise NMAEs of 1.45-3.20\%, while the constrained LA branches have errors of 2.12-5.78\%. The largest TA mismatch occurs in design (i), whose simulated frequencies fall below the target toward X. For LA tuning (Figure~\ref{fig:inverse-design-results}a, lower), the targets vary \(c_L/c_0\) from \(0.1975\) to \(0.5971\) at fixed \(c_T/c_0=0.2484\). The four designs reproduce the ordering and separation of those targets, with LA errors of 0.40-3.43\% and errors of 1.96-6.91\% in the constrained TA branches. The separation of the constrained TA curves toward X identifies where preservation of the companion response becomes less accurate at finite wavelengths. Notably, GraphPhononic reproduces the prescribed variation in either polarization while approximately preserving the companion dispersion response across target families spanning conventional \(c_L>c_T\) and reversed \(c_T>c_L\) wave-speed orderings. To assess agreement with the paired response, we also report global NMAE, defined in \nameref{sec:performance-metrics}. This shared normalization summarizes the overall frequency mismatch, while branch-wise NMAEs quantify relative errors in each polarization. The three TA-tuning designs yield global NMAEs of 2.00-3.98\%, while the four LA-tuning designs yield values of 1.60-3.73\%. Thus, the average frequency mismatch remains below 4\% of the paired target range across all seven examples. Together with the reproduced target ordering and branch-wise errors, these results support selective tuning of one polarization while approximately preserving the other.

Such selective tuning is relevant to graded elastic lenses, which guide and focus waves through a spatial variation in refractive index \cite{jin2016gradient-59e,beoletto2024thin-lens-e33}. At a selected frequency, the refractive index of each polarization is determined by its phase velocity relative to that in a reference medium. In the long-wavelength limit, index is inversely proportional to wave speed, so the prescribed speed ranges correspond to maximum-to-minimum index ratios of 2.56 for TA and 3.02 for LA. Selective branch tuning therefore suggests a route to graded structures with a varying refractive index for one polarization and an approximately uniform index for the other.

\subsubsection{Dispersion shaping at prescribed long-wavelength speeds}
\label{sec:inverse-dispersion-shaping}

A prescribed long-wavelength wave speed leaves the evolution of a dispersion branch away from \(\Gamma\) unspecified. The three paired TA and LA targets in Figure~\ref{fig:inverse-design-results}b are constructed analytically from a fixed pair of initial slopes $s_T=0.15783$ and $s_L=0.24511$ selected from the training dataset. Each branch follows its initial linear trend before approaching a plateau through an exponential transition. The transition begins at $q_0=0.9$, $0.4$, and $0.1$ for designs (i), (ii), and (iii), respectively, with a common transition width of 0.05. Moving this transition toward \(\Gamma\) jointly for both polarizations produces earlier flattening and lower plateau frequencies while preserving the prescribed long-wavelength speeds. The target equation and parameter selection are given in \nameref{sec:dispersion-shaping-targets}. Design (i), at 16.3\% relative density, demonstrates extended nearly linear dispersion, particularly for the TA branch. The LA branch develops curvature earlier and more gradually. The TA and LA curves have NMAEs of 0.24\% and 2.77\%, respectively, with initial-slope errors of 1.4\% and 10.2\%. The transverse response therefore closely reproduces both the prescribed long-wavelength speed and the extended nearly linear branch shape. Designs (ii) and (iii), with relative densities of 25.0\% and 5.0\%, target earlier transitions toward plateaus. Both structures produce pronounced flattening in the two polarizations, with progressively lower plateau frequencies. In design (ii), the TA branch becomes nearly horizontal, while LA approaches its plateau more gradually. Their NMAEs are 2.97\% and 3.77\%, with initial-slope errors of 0.1\% and 4.1\%, respectively. Design (iii) extends flattening toward lower wavenumbers, closely reproducing the early LA transition while showing a broader, delayed TA transition. Its transverse plateau lies above the target and its longitudinal plateau below it, giving NMAEs of 15.57\% and 20.1\%. Initial-slope errors are 19.0\% and 14.3\%, respectively. Both branches develop extended plateaus with small residual slopes, establishing sustained regions of low group velocity within the same low-density structure. 

These results show how long-wavelength speed requirements can be combined with branch-shape targets to pursue different propagation functions within the same truss design space. Through the relation $v_{g,j}/c_{T,s}=2\,d\Omega_j/dq$, dispersion shaping determines how group velocity changes across wavelengths. Extended nearly linear branches offer candidates for transmitting pulses with reduced dispersive spreading \cite{Ma2015}. Joint plateau formation provides a basis for slowing both longitudinal and transverse waves within one architecture, opening opportunities for elastic-wave delay involving both polarizations.
A natural extension is to prescribe a spatial sequence of paired dispersion targets and identify corresponding truss unit cells. Varying the plateau frequencies along such a structure could place regions of slow propagation at different positions for different frequency components, supporting spatial concentration and rainbow trapping \cite{Telgen2024}. The inverse-design framework could therefore supply the local architectures needed to translate a desired distribution of wave propagation into a graded truss structure.

\FloatBarrier
\subsection{Surrogate accuracy and the contribution of physics conditioning}
\label{sec:surrogate-validation}

\begin{figure}[H]
    \centering
    \includegraphics[width=\linewidth]{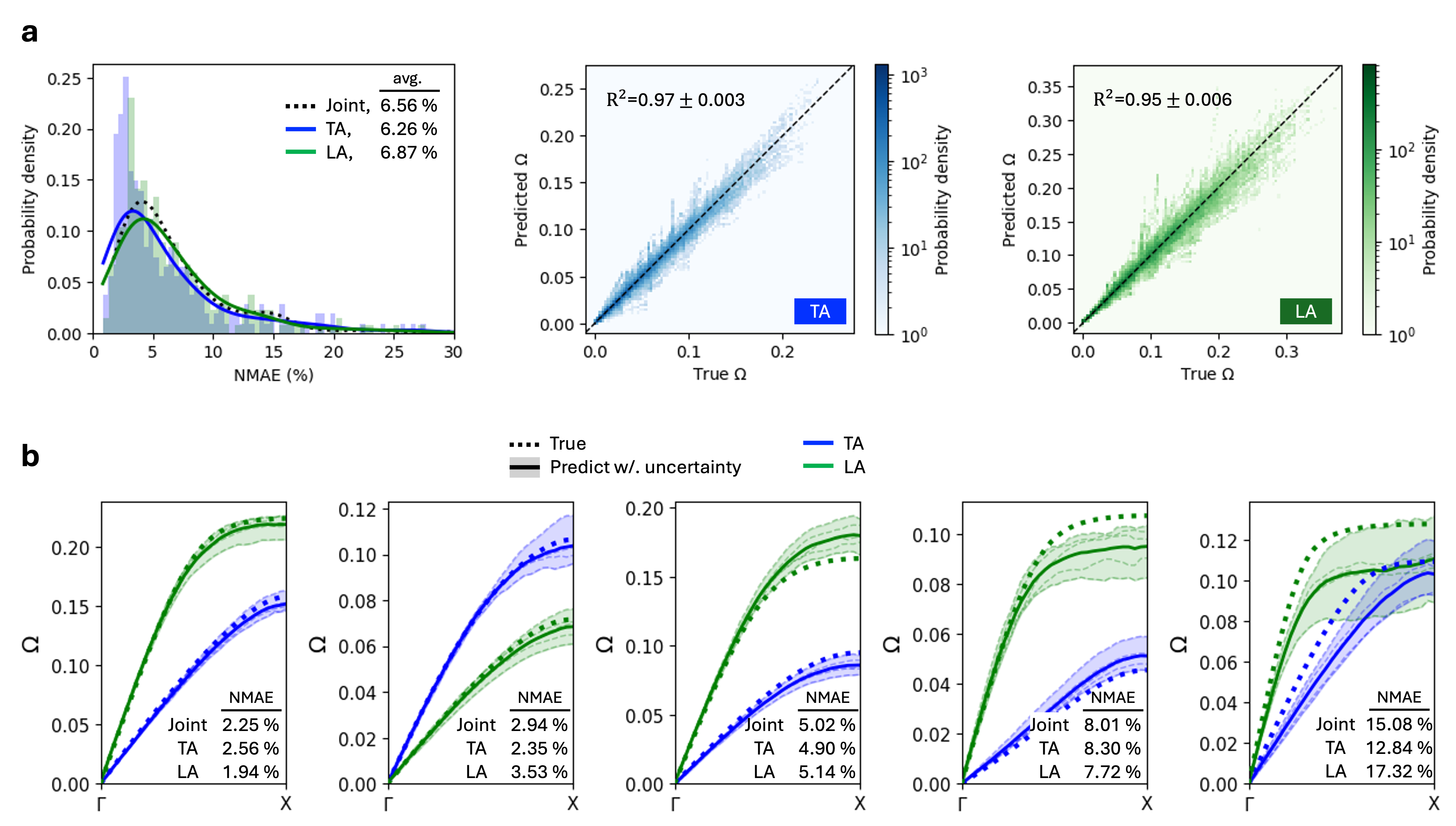}
    \caption{\textbf{Surrogate prediction of paired acoustic branches for 257 held-out structures within the training density range.} (a) Left, distributions of per-structure NMAE averaged across five independently trained models. Joint denotes the equally weighted TA/LA error. The display spans 0--30\% NMAE, while reported means include all evaluated structures. Middle and right, two-dimensional histograms of predicted versus true normalized frequencies for TA and LA, pooling individual predictions across structures, path points, and runs. Color indicates counts on logarithmic scales. Diagonals indicate exact agreement, and $R^2$ annotations report the mean and sample standard deviation of pooled scores calculated separately for each run. (b) Five examples near the 5th, 17th, 50th, 75th, and 95th percentiles of the combined error averaged across runs, ordered from left to right. Dotted curves show ground truth, pale dashed curves individual predictions, solid curves their mean, and shading the pointwise minimum--maximum range across runs. Annotations give branch-wise and combined NMAEs averaged across runs. Blue and green denote TA and LA, respectively, and $\Omega=fa/c_{T,s}$.}
    \label{fig:forward-heldout}
\end{figure}

The inverse searches use surrogate predictions to compare candidate structures before numerical verification. We evaluate prediction accuracy across the dispersion curves and examine how physics conditioning improves their initial slopes. Five models were trained independently using different random seeds to assess variability across training runs. Results are reported as the mean and sample standard deviation across these runs. For the 257 held-out graph--response pairs, the physics-conditioned model achieves a TA NMAE of $(6.26\pm0.32)\%$ and an LA NMAE of $(6.87\pm0.35)\%$. Calculating \(R^2\) across all test curves and sampled wavenumbers within each run gives \(R^2=0.971\pm0.003\) for TA and \(R^2=0.950\pm0.006\) for LA. The branch-wise NMAE weights structures equally after normalization by their response ranges, whereas \(R^2\) summarizes agreement across all sampled frequencies. Figure~\ref{fig:forward-heldout} shows the error distributions and representative predicted responses. Five examples near the 5th, 17th, 50th, 75th, and 95th percentiles of the equally weighted TA/LA error have combined NMAEs of 2.25\%, 2.94\%, 5.02\%, 8.01\%, and 15.08\%, respectively. These example errors are averaged across the five training runs. The lower-error examples reproduce the ordering and curvature of both branches closely. In the highest-error example, the predicted LA branch flattens below the true branch, while TA predictions rise more gradually over the middle of the path. The individual predictions and their pointwise range also show how the predicted branch shapes vary across training runs.

Physics conditioning introduces a long-wavelength prior whose accuracy depends on the underlying structural approximation. Periodic homogenization using beam elements estimates wave speeds from the effective stiffness obtained by periodic unit-cell deformation. Comparing these estimates with wave speeds extracted from solid finite-element dispersion calculations along $\Gamma$--X reveals deviations that increase as relative density approaches 0.25. The beam-element representation approximates the struts and junctions \cite{Lumpe2021,Makatura2023}. Differences can reflect strut thickness, junction compliance, rotational inertia, and three-dimensional stress effects beyond the slender-strut approximation. Their separate contributions are not isolated by this comparison. These deviations motivate retaining a learned correction to the homogenization-derived scales across the density range. To evaluate the contribution of the conditioning strategy, we compare the physics-conditioned model with a direct variant that predicts branch scales from learned graph and density features. This variant removes both the explicit $\sqrt{\bar\rho}$ density transformation and the multiplicative correction to the homogenization prior, so the comparison assesses their combined contribution. The four evaluation conditions combine seen or unseen graphs with relative densities within or outside the training interval, $\bar\rho\in[0.05,0.25]$. Seen graphs are drawn from the training set, while unseen graphs are drawn from the held-out test set. For the density tests, seen graphs retain their training-set connectivity and nodal coordinates and are evaluated at newly assigned densities. Unseen graphs retain their original test-set densities for the in-range condition and receive new densities for the out-of-range condition. Both model variants are evaluated on the same 100 graph--response pairs per condition across five training runs. Physics conditioning improves TA full-curve accuracy in all four conditions, with larger absolute reductions when relative density lies outside the training range. For unseen graphs evaluated outside this range, the TA NMAE decreases from 16.9\% to 10.8\%, while the LA NMAE decreases from 14.5\% to 13.4\%. Within the training density range, TA predictions also improve for both graph groups, whereas LA full-curve errors change comparatively little. The near-$\Gamma$ comparison reveals a stronger improvement across both polarizations. For unseen graphs outside the training density range, the mean absolute percentage slope error decreases from 24.9\% to 10.7\% for TA and from 18.3\% to 7.4\% for LA. Similar reductions occur for seen graphs evaluated outside the training density range. These errors are evaluated on the complete predicted curves after combining shape and scale. The results therefore support physics conditioning as a means of improving the predicted long-wavelength response when relative density changes. The smaller improvement in LA full-curve accuracy also shows that better initial-slope agreement does not produce a uniform improvement along the entire branch.

\FloatBarrier
\section{Discussion}
\label{sec:discussion}
In this work, we present GraphPhononic, an inverse-design framework that integrates autoregressive graph generation, a physics-conditioned surrogate, and Monte Carlo tree search to design three-dimensional truss metamaterials. By jointly targeting longitudinal and transverse acoustic dispersion along the bulk-periodic \(\Gamma\)--X path, the framework connects prescribed long-wavelength wave speeds and finite-wavelength branch shapes to unit-cell architecture. The explored response space reveals substantial architectural freedom, encompassing conventional and reversed wave-speed ordering and branch shapes ranging from nearly linear to strongly dispersive. Finite-element verification of generated structures yields a combined NMAE of approximately 6\% for paired targets unseen during training. Selective tuning demonstrates that either polarization can be adjusted while approximately preserving its companion response. Dispersion shaping further demonstrates access to extended nearly linear branches and joint plateau formation under prescribed long-wavelength speed targets. Together, these results establish useful freedom to tailor two responses that arise from the same architecture. Physics conditioning supports this capability through improved initial-slope prediction, including at relative densities outside the training range. The broader opportunity is to translate desired longitudinal and transverse wave behavior into architectural design requirements. Prescribing a spatial sequence of paired dispersion targets could guide the selection of unit cells for graded trusses with tailored phase accumulation and wave delay. Extending the targets to additional directions and incorporating mechanical constraints would further support the design of architected materials that combine load-bearing requirements with prescribed elastic-wave behavior.

\section{Materials and Methods}
\label{sec:methods}

\subsection{Truss design space}
\label{sec:truss-design-and-radius}
The cubic cell is decomposed into 48 equivalent tetrahedral smallest representative volumes. A graph defined within one SRV is expanded by cubic symmetry operations, enforcing invariance under $90\degree$ rotations and reflections about the Cartesian directions, together with reflections across the $45\degree$ diagonal planes. Within the SRV, the graph edges define strut connectivity, and the node positions define the embedded geometry. Node positions are specified in natural coordinates before symmetry expansion, so a small local graph compactly determines the full three-dimensional unit cell. To balance geometric diversity with efficient exploration of the design space, we discretize each SRV edge into five positions, including the vertices. A local truss graph is generated by selecting 3--4 of these nodes and connecting them sequentially before symmetry expansion. Graph-validity rules exclude degenerate or disconnected configurations. We then merge redundant nodes and remove duplicate or overlapping members before simulation. The resulting library emphasizes distinct, physically realizable truss lattices.

\subsection{Radius realization}
\label{sec:radius-realization}

For a given graph and prescribed relative density $\bar\rho$, the uniform strut radius is determined by Monte Carlo volume integration \cite{stollberg2025multiscale-249} combined with Brent's root-finding method \cite{Brent1973}. The volume estimate accounts for strut intersections and periodic boundary sharing, enabling accurate realization of the prescribed relative density. Using a fixed set of $N_{\mathrm{sample}}=200{,}000$ uniformly distributed points within the unit cell, the occupied solid fraction is estimated as $\widehat\rho_{\mathrm{mc}}(r)=N_{\mathrm{solid}}(r)/N_{\mathrm{sample}}$, where $N_{\mathrm{solid}}(r)$ counts points inside at least one strut. Brent's method determines the radius $r_{\mathrm{mc}}$ satisfying $\widehat\rho_{\mathrm{mc}}(r_{\mathrm{mc}})\approx\bar\rho$. The resulting radius $r_{\mathrm{mc}}$ is used in both the solid finite-element simulations and beam-element homogenization (see \nameref{sec:forward-model}).

During inverse search, repeated Monte Carlo integration for each candidate graph and density would increase the evaluation cost. We therefore approximate the Monte Carlo radius using a fitted correction to the boundary-weighted estimate $r_{\mathrm{share}}=\sqrt{\bar\rho V_{\mathrm{cell}}/(\pi\sum_{e\in E}w_e l_e)}$ \cite{Lumpe2021}. Here, $V_{\mathrm{cell}}=a^3$, $l_e$ is the strut length, and $w_e=1$, $1/2$, or $1/4$ for interior, face-shared, or edge-shared struts, respectively. A linear least-squares model is fitted to $\log(r_{\mathrm{mc}}/r_{\mathrm{share}})$ using Monte Carlo radii from the training dataset. Its inputs include relative density, $r_{\mathrm{share}}$, and graph descriptors of connectivity and strut lengths, including node and edge counts, degree statistics, and total and boundary-weighted strut lengths. The search radius is
\begin{equation}
\hat r=r_{\mathrm{share}}\exp\!\left[\hat\delta_r(G,\bar\rho)\right],
\qquad
\hat\delta_r\approx\log\!\left(\frac{r_{\mathrm{mc}}}{r_{\mathrm{share}}}\right).
\label{eq:inverse-radius-correction}
\end{equation}

The fitted correction reproduces the Monte Carlo radii with $R^2=0.961$ on the training set. The radius is updated whenever a candidate's relative density changes, before evaluating its homogenization prior and predicted dispersion. Selected designs are assigned Monte Carlo radii before finite-element verification.

\subsection{Finite element simulation}\label{sec:simulations}
Bulk-periodic dispersion was computed using finite-element eigenfrequency analysis in the Solid Mechanics module of COMSOL Multiphysics 6.0, automated through a Python workflow using the \texttt{mph} package. Cubic unit cells with $a=10$ mm and Monte Carlo radii (see \mbox{\nameref{sec:radius-realization}}) were modeled as undamped isotropic linear elastic solids with constituent Young's modulus $E_s=470.4$ MPa, density $\rho_s=1050$ kg m$^{-3}$, and Poisson's ratio $\nu_s=0.3$. Bloch--Floquet conditions on all three pairs of opposite faces represented an infinite three-dimensional lattice. The structures are meshed using four-node tetrahedral elements with a maximum element size equal to the strut radius, depending on the structure and relative density. The first 10 eigenfrequencies were computed at 41 uniformly spaced wavevectors along the principal $\Gamma$--X direction, with $\mathbf{k}=(k,0,0)$ and $0\leq k\leq\pi/a$. Frequencies and wavevectors are expressed as $\Omega$ and $q$, respectively, using the normalization in \nameref{sec:dispersion-response-space}. Constituent Poisson's ratio retains an influence on the normalized response, with frequency shifts most noticeable among higher-frequency optical branches. Simulation outputs are checked for failed solves, insufficient frequency coverage, coarse wavevector sampling, and inconsistent acoustic branches. Flagged cases are recomputed, corrected after inspection, or excluded. Retained responses are paired with the cleaned graphs and radii used in their simulations.

\subsubsection{Mode tracing via eigenvalue-based bipartite matching}\label{sec:mode-tracing}
We use sequential prediction and bipartite matching to identify the acoustic branches along $\Gamma$--X \cite{Gnecco2018,Bacigalupo2022,Bause2010,Pradovera2024}. The raw data contains $N_m$ eigenfrequencies at each of $N_k$ sampled wavevectors. At the first wavevector after $\Gamma$, the frequencies at $\Gamma$ serve as the predicted values. At subsequent wavevectors, the predicted frequencies \(\{\hat f_p(k_i)\}_{p=1}^{N_m}\) are obtained by linear extrapolation from the two preceding matched frequencies on each branch. These predictions are compared with the raw eigenfrequencies $\{f_q(k_i)\}_{q=1}^{N_m}$ through the cost matrix $C_{pq} = \left| \hat f_p(k_i) - f_q(k_i) \right|$. The branch assignment is then obtained by solving the resulting minimum-cost one-to-one matching problem using a linear-assignment solver. This gives a correspondence between predicted branches and raw eigenvalues at each step, after which the matched eigenvalues are reordered and propagated along the full wavevector path. 

Cubic symmetry enforces transverse degeneracy along $\Gamma$--X. Among the three traced acoustic branches emerging from $\Gamma$, the pair with the smallest mean frequency difference is assigned as TA and the remaining branch as LA. One representative TA branch is retained with the LA branch for learning. This frequency-based assignment uses the symmetry of the selected direction to identify polarization. Matching can become ambiguous at higher frequencies, near avoided crossings, or along directions such as $\Gamma$--M where transverse degeneracy is lifted. Eigenvector-derived information, including displacement fields, power flow, or mode shapes, can provide stronger modal correspondence \cite{Yu2025,Gravenkamp2023,lu2020mode-8af}, albeit with additional simulation outputs and higher data-generation cost.

\subsection{Forward model}
\label{sec:forward-model}

The surrogate predicts paired TA and LA branches along $\Gamma$--X using the frequency and wavevector normalization (see \nameref{sec:dispersion-response-space}). The graph encoder receives nodal coordinates, strut lengths, and connectivity. Relative density $\bar\rho$ is encoded separately. All two-component quantities below are ordered as TA and LA.

The graph encoder updates node and edge features through four message-passing blocks of width 128, then uses separate attention-weighted pooling to obtain node and edge descriptors for each graph. These descriptors are concatenated with the encoded relative density and supplied to two independently parameterized mergers, producing separate latent vectors $\mathbf{z}_{\mathrm{shape}}$ and $\mathbf{z}_{\mathrm{scale}}$ from the shared encoded inputs. The shape decoder maps $\mathbf{z}_{\mathrm{shape}}$ to a sequence along the sampled wavevector path and predicts the TA and LA branch shapes jointly. It uses transposed convolutions, nearest-neighbor resizing to the sampled path, and a bidirectional gated recurrent unit followed by a joint linear TA/LA readout. The predicted shapes $\hat{\mathbf{y}}_{\mathrm{shape}}$ are multiplied by the branch scales $\hat{\mathbf{s}}$ to obtain the normalized dispersion,
\begin{equation}
    \hat{\boldsymbol\Omega}(q)
    =\hat{\mathbf{s}}\odot\hat{\mathbf{y}}_{\mathrm{shape}}(q),
    \label{eq:forward-branch-decomposition}
\end{equation}
where $\odot$ denotes component-wise multiplication.

The scale prior is calculated by periodic homogenization using Euler--Bernoulli beam elements with the same nodal geometry, connectivity, and Monte Carlo radius as the solid simulations \cite{Lumpe2021,Makatura2023}. The radius obtained in \mbox{\nameref{sec:radius-realization}} defines the beam cross sections. Along $\Gamma$--X, the effective stiffnesses $C_{11}^{H}$ and $C_{44}^{H}$ give the long-wavelength speeds $c_T^{H}=\sqrt{C_{44}^{H}/\rho_{\mathrm{eff}}}$ and $c_L^{H}=\sqrt{C_{11}^{H}/\rho_{\mathrm{eff}}}$, where $\rho_{\mathrm{eff}}=\bar\rho\rho_s$ is the effective mass density, neglecting mass in the void phase. The relation $c_\alpha=2c_{T,s}(d\Omega_\alpha/dq)_{\Gamma}$ converts the homogenized speeds into the branch-scale prior, which is transformed by relative density as
\begin{equation}
    \mathbf{s}_{\mathrm{phys}}=\frac{[c_T^{H},c_L^{H}]}{2c_{T,s}},
    \qquad
    \tilde{\mathbf{s}}_{\mathrm{phys}}=\sqrt{\bar\rho}\,\mathbf{s}_{\mathrm{phys}}.
    \label{eq:forward-scale-prior}
\end{equation}

The prior describes the long-wavelength limit, while the training scales are estimated over a finite interval near $\Gamma$, as defined below. The scale decoder uses a multilayer perceptron that receives $\mathbf{z}_{\mathrm{scale}}$, the logarithm of $\tilde{\mathbf{s}}_{\mathrm{phys}}$, and relative density. Its two outputs are log-scale residuals $\boldsymbol\delta$, bounded component-wise to $[-0.5,2]$. The corrected scale in the transformed space and the scale used for dispersion prediction are
\begin{equation}
    \widehat{\tilde{\mathbf{s}}}
    =\tilde{\mathbf{s}}_{\mathrm{phys}}\odot\exp(\boldsymbol\delta),
    \qquad
    \hat{\mathbf{s}}=\frac{\widehat{\tilde{\mathbf{s}}}}{\sqrt{\bar\rho}}.
    \label{eq:forward-scale-correction}
\end{equation}

\subsection{Training protocol}
\label{sec:forward-training}

The training, validation, and test partitions contain 4,600, 255, and 257 graph--response pairs, respectively. The same partition is used across all forward-model training runs and for imitation learning.

For reinforcement learning, we generate 8,000 paired TA and LA target responses by rescaling and recombining dispersion branches from the training dataset. Seventy percent are constructed by multiplying the TA and LA branches of a randomly selected training response by independent factors sampled uniformly between 0.6 and 1.4. The remaining targets combine the TA branch of one training response with the LA branch of another, without additional scaling. These operations introduce new frequency scales and polarization pairings using branch shapes inherited from simulated structures.
Candidates are selected according to their separation from the training responses. Each candidate is compared with its 20 nearest paired training responses using the equally weighted mean of the TA and LA NMAEs, normalized by the candidate branch ranges. The average error over these neighbors defines a distance score. Applying the same calculation within the training dataset, excluding self-comparisons, provides a distribution of distances between existing responses. We retain 25\%, 40\%, and 35\% of the targets within the 75th–90th, 90th–95th, and 95th–99th percentile intervals of this distribution, respectively. This selection exposes the policy to targets with increasing departures from the simulated training responses.

Each TA and LA branch is resampled by cubic interpolation onto 32 uniformly spaced positions along $0\leq q\leq1$. For each true branch $\Omega_\alpha$, with $\alpha\in\{T,L\}$, the scale $s_\alpha$ is the mean finite-difference slope over the first three wavevector intervals near $\Gamma$. Dividing by this scale defines the true shape,
\begin{equation}
    y_{\mathrm{shape},\alpha}(q)=\frac{\Omega_\alpha(q)}{s_\alpha}.
    \label{eq:initial-slope-normalized-shape}
\end{equation}
True scales are transformed as $\tilde{\mathbf{s}}=\sqrt{\bar\rho}\,\mathbf{s}$. The model minimizes separate mean squared errors for branch shapes and transformed scales, together with a full-curve loss on the predicted dispersion. A smoothness regularization term penalizes squared differences between adjacent shape values. Five models are trained independently with different random seeds. The shape, scale, and full-curve losses each have weight $0.5$, while the smoothness penalty has weight $10^{-3}$. Models are trained using AdamW with a learning rate of $10^{-3}$, weight decay of $0.01$, and batch size of 64. Training proceeds for up to 5000 epochs, with validation every 100 epochs and early stopping after 500 epochs without improvement. The checkpoint with the lowest validation NMAE is retained.

\subsection{Performance metrics}
\label{sec:performance-metrics}
For a true branch $y$ and a surrogate prediction $\hat y$, the normalized mean absolute error (NMAE) is
\begin{equation}
\mathrm{NMAE}=
\frac{\displaystyle\sum_{i=1}^{N_q}\left|\hat y_i-y_i\right|}
{N_q\left(y_{\max}-y_{\min}\right)}\times100\%.
\label{eq:inverse-branch-error}
\end{equation}
Here, $N_q$ is the number of evaluated wavevector positions. The sampled frequencies are $y_i=y(q_i)$ and $\hat y_i=\hat y(q_i)$, with $y_{\max}=\max_i y_i$ and $y_{\min}=\min_i y_i$. $\mathrm{NMAE}_{\mathrm{TA}}$ and $\mathrm{NMAE}_{\mathrm{LA}}$ quantify the average mismatch for the transverse and longitudinal branches, respectively, normalized by each true branch's frequency range. Combined NMAE is their equally weighted mean. Inverse search uses this mean as the paired matching objective, with $y$ denoting the target response. During search, $\hat y$ is the surrogate prediction. For final verification, it is replaced by the simulated response of the generated structure.

Global NMAE instead uses the full frequency range of the paired target as a shared denominator to assess agreement with both branches jointly. Unless otherwise specified, NMAE refers to the branch-wise error, while combined and global NMAEs are explicitly identified. 

Initial-slope agreement is quantified by the absolute percentage error 
\begin{equation}
    \mathrm{APE}_{s,\alpha}=\frac{\left|s_\alpha^{\mathrm{pred}}-s_\alpha^{\mathrm{true}}\right|}{\left|s_\alpha^{\mathrm{true}}\right|}\times100\%,
    \qquad \alpha\in\{T,L\}.
    \label{eq:initial-slope-percentage-error}
\end{equation}
Here, $s_\alpha^{\mathrm{true}}$ and $s_\alpha^{\mathrm{pred}}$ denote the true and predicted initial slopes, respectively, estimated over the first three wavevector intervals near $\Gamma$, spanning four points. Predicted slopes are calculated from the completed dispersion curves after combining shape and scale. For inverse-design verification, the same expression compares the simulated slope with the target slope. Averaging these errors over evaluated structures gives the mean absolute percentage error (MAPE).

For forward-model evaluation, NMAEs and initial-slope errors are averaged over structures within each training run. The coefficient of determination $R^2$ is calculated separately for each polarization using all evaluated structures and sampled wavenumbers within that run. The resulting scores are reported as the mean and sample standard deviation across five independently trained models in \nameref{sec:surrogate-validation}.

\subsection{Target dispersion responses}
\label{sec:dispersion-shaping-targets}
To generate targets showcasing selective polarization tuning (see \nameref{sec:inverse-selective-tuning}), we construct 200 paired TA and LA responses, with representative examples shown in Figure~\ref{fig:inverse-design-results}a. Five fixed initial slopes are selected at evenly spaced percentiles between the 5th and 95th percentiles of the corresponding training-slope distribution. At each fixed slope, two paired training responses with similar companion slopes and different normalized branch shapes provide the templates. Each template generates ten targets by varying the tuned slope below and above the median of nearby training responses, including values beyond their 5th and 95th percentiles. Both branches are multiplied by their prescribed-to-source slope ratios, keeping the companion target identical throughout each family. Repeating this construction for TA and LA tuning produces 20 families of ten targets.

Selective tuning rescales branch shapes taken from the training dataset. For dispersion shaping, we construct target branches analytically to vary the wavenumber at which they begin to flatten while keeping their prescribed long-wavelength speeds fixed. Each branch follows its prescribed initial slope before approaching a plateau through an exponential transition. For polarization $j\in\{T,L\}$, the target normalized frequency is
\begin{equation}
y_j(q)=
\begin{cases}
s_jq, & q\le q_0,\\
s_j\left[q_0+w\left(1-\exp\!\left[-\dfrac{q-q_0}{w}\right]\right)\right], & q>q_0,
\end{cases}
\label{eq:dispersion-shaping-target}
\end{equation}
where $s_j$ is the initial slope, $q_0$ marks the beginning of the transition, and $w$ controls its width. The asymptotic plateau frequency is $s_j(q_0+w)$, so shifting the transition toward $\Gamma$ lowers the plateau frequency at fixed initial slope.

We select three TA/LA slope pairs from the training dataset to define the prescribed speeds. Initial slopes for this target construction are estimated by fitting a line through the origin to the first three wavevector points, including $\Gamma$. For each of the 25th, 50th, and 75th percentiles of the TA slope distribution, we identify the 5\% of training responses with the closest TA slopes. The percentile TA value and the median LA slope of these responses define a candidate pair. We then select the nearest pair belonging to an actual training response, using Euclidean distance with each slope coordinate divided by its training-set standard deviation. This preserves an observed combination of longitudinal and transverse slopes. For each selected pair, the transition position $q_0$ varies from $0.1$ to $0.9$ in increments of $0.1$, with a fixed transition width $w=0.05$. Both branches share these transition parameters, producing 27 paired targets.

\section*{Acknowledgements}
This work was supported by the National Science Foundation (NSF) under DMREF Award No. 2119545. We thank Mourad Oudich and Derek Xu for insightful discussions. We use OpenAI ChatGPT to proofread the abstract and main text of the manuscript.

\bibliography{../references}

\end{document}